%% file: main.tex
\documentclass[11pt,letterpaper]{article}

\usepackage[margin=1in]{geometry}
\usepackage[T1]{fontenc}
\usepackage{lmodern}
\usepackage{amsmath,amssymb,amsthm}
\usepackage{thmtools,thm-restate}
\usepackage{graphicx}
\usepackage{microtype}
\usepackage{algorithm,algpseudocode} 
\usepackage{xcolor}
\definecolor{refblue}{HTML}{224C9A}
\definecolor{citegreen}{HTML}{17613E}
\usepackage[colorlinks=true,linkcolor=refblue,citecolor=citegreen,
            urlcolor=refblue]{hyperref}

\usepackage{tikz}
\usetikzlibrary{decorations.pathreplacing}
\usepackage{booktabs}

\makeatletter
\@ifundefined{newcounteralias}{}{%
  \renewcommand\thmt@autorefsetup{%
    \@xa\def\csname\thmt@envname autorefname\@xa\endcsname\@xa{\thmt@thmname}%
  }%
}
\makeatother
\newtheorem{theorem}{Theorem}
\newtheorem{lemma}[theorem]{Lemma}

\theoremstyle{definition}

\theoremstyle{remark}
\newtheorem{remark}[theorem]{Remark}

\title{Sharp Binary Search with Distributional Predictions}
\author{Bob Dong\thanks{Johns Hopkins University.
  Email: \href{mailto:bdong9@jh.edu}{\texttt{bdong9@jh.edu}}.}}
\date{}

\begin{document}
\maketitle

\begin{abstract}
We revisit the classical problem of binary search in the learning-augmented
setting: the hidden index is drawn from an unknown distribution $p$, and the
algorithm is given a predicted distribution $\hat{p}$. Prior work by Dinitz et
al.\ (NeurIPS 2024) gives an \emph{asymptotically} tight algorithm that finds the
index using $O(H(p) + \log \eta)$ queries in expectation, where $H(p)$ is the
Shannon entropy of $p$ and $\eta$ is the earth mover's distance between $p$ and
$\hat{p}$.

We go one step further and determine the optimal worst-case query complexity
\emph{including the leading constant}. We give an algorithm that uses at most
$H(p) + \log\eta + 2\log\log\eta + 4$ queries in expectation on every instance with
$\eta \ge 4$. We also construct a family of hard instances such that every algorithm
needs at least $H(p) + \log \eta$ queries in expectation on at least one of them.

Unlike the algorithm of Dinitz et al., which alternates between two search
procedures in phases of doubling length, our algorithm is very simple: it
reweighs the predicted distribution once, and then repeatedly queries the
weighted median. The key idea is to reweigh by convolving the prediction with
heavy-tailed noise, decaying as $1/(d \log^2 d)$ at distance $d$, which makes
the search robust to prediction errors of every magnitude at once.

The results and the writing were produced in collaboration with Claude (Anthropic).
\end{abstract}

\section{Introduction}
Within the last decade, the \emph{beyond worst-case analysis} of algorithms has gained significant attention within the theory community. One way to go beyond the worst case is to augment algorithms with advice, an approach known as \emph{algorithms with predictions}. In its strongest form, we make no assumptions about the quality of the prediction, and we aim to design algorithms that exploit the prediction when it is accurate, retain robustness guarantees when it is inaccurate, and have performance that degrades \emph{smoothly} with the prediction error. 

Perhaps the simplest example is searching for a target at an unknown index $j$ in a sorted array of $n$ elements. Classical binary search finds the target using $O(\log n)$ queries. However, if we are given a prediction $i$ of where the target \emph{might} be, we can run the ``doubling'' search algorithm of~\cite{BENTLEY197682} starting from $i$ and achieve a query complexity of $O(\log|i - j|)$. This simple idea satisfies all three conditions above: the query complexity is $O(1)$ when the prediction is accurate, is never worse than $O(\log n)$ since $|i - j| \le n$, and grows only logarithmically with the prediction error $|i - j|$.

However, a single predicted index is often not the direct output of an ML
system, which typically produces a \emph{distribution} $\hat{p}$ over the
possible indices. Collapsing $\hat{p}$ to a single index, such as its mode or
median, can discard useful information. This motivated Dinitz et
al.~\cite{3737916.3740787} to generalize binary search to the
\emph{distributional setting}, in which the hidden index is drawn from an
unknown true distribution $p$ and the algorithm is given a predicted
distribution $\hat{p}$ of unknown quality. They give an algorithm that uses
$O(H(p) + \log \eta)$ queries in expectation, where $H(p)$ is the Shannon
entropy of the \emph{true} distribution $p$ and $\eta$ is the earth mover's
distance between $p$ and $\hat{p}$. They complement it with a lower bound that
matches up to \emph{constant factors}.

However, query complexity is a measure that does \emph{not} depend on the model
of computation, so it is natural to ask for more than optimality up to constant
factors and to care about the constants \emph{themselves}. This is quite
important especially for sublinear algorithms, since the search space might not
be large enough for the constants to be negligible. In practice, for most $n$
that are realistic, $\log n$ is small, and any \emph{big} constant makes the effect non-negligible. This is why binary search is considered \emph{extremely}
efficient. It uses at most $\lfloor \log n \rfloor + 1$ queries, not
just $O(\log n)$, and a simple decision tree bound shows that this is in fact
exactly optimal in the worst case. 

In contrast, the algorithm of~\cite{3737916.3740787} is shown to use at most
$4H(p) + 8\max(\log \eta + 2, 1) + 8$ queries in expectation, but the lower
bound is not complementary in the same sense: it matches the upper bound only
up to constant factors. This leaves a gap between what is achievable and what
is necessary. Are these really the sharpest constants one can get?

\subsection{Our Result}
Before answering this question, we make an observation. One usually thinks of
the prediction as a noisy version of the truth. Reversing the roles of the
predicted distribution $\hat{p}$ and the true distribution $p$, we can instead
think of the hidden index as the predicted index plus some error. If the error
is drawn from a known distribution $\varepsilon$, independently of the
predicted index, then the hidden index is distributed exactly as
$\hat{p} \ast \varepsilon$, and we can run the classical weighted median
algorithm, which always queries the weighted median, on $\hat{p} \ast
\varepsilon$. This is very close to optimal by~\cite{10.1007/BF00264563, doi:10.1137/0206017}.

\subsubsection{The (Re)weighted Median Algorithm}\label{The (Re)weighted Median Algorithm}
Unfortunately, we know neither the distribution of the error nor its
relationship with $\hat{p}$. Nevertheless, we can still convolve $\hat{p}$ with
a single, ``one-size-fits-all'' noise distribution $\hat{\varepsilon}$, symmetric
and non-increasing in the distance from its center, and run the weighted median
algorithm on the result.

\input{idea_figure}

How should we choose $\hat{\varepsilon}$? The choice is dictated by a simple
trade-off. An index within distance $d$ of predicted mass $m$ receives weight
at least $m \cdot \hat{\varepsilon}(d)$, and is therefore found within about
$\log(1/m) + \log(1/\hat{\varepsilon}(d))$ queries. To pay only $\log d$ for an
error of magnitude $d$, for every $d$ at once, we would like
$\hat{\varepsilon}(d) \approx 1/d$. But $\sum_d 1/d$ diverges, so no
probability distribution has this tail. We therefore take
$\hat{\varepsilon}(d) \approx 1/(d \log^2 d)$, which is essentially the
heaviest tail that is still summable. The price is only an additive
$2 \log\log d$, whereas any polynomially lighter tail, such as $1/d^2$, would
multiply the $\log d$ term by a constant larger than $1$.

Our algorithm is thus very easy to describe: convolve $\hat{p}$ with
$\hat{\varepsilon}$ once, and run the weighted median algorithm on the resulting
weights. Figure~\ref{fig:idea} illustrates the idea. We give a more formal description of algorithm in Section~\ref{sec:algorithm}. The guarantee above holds for every index and does not require the
error to be independent of the predicted index. Averaging it over the hidden
index gives our main upper bound, which we formally prove in Section~\ref{sec:proof of upper bound}.

\begin{restatable}{theorem}{mainresult}\label{thm:main}
There is a deterministic algorithm that, given only $\hat{p}$, finds the hidden index
using at most $H(p) + \log(\eta+2) + 2\log\log(\eta+2) + 2$ queries in expectation, for
all distributions $p$ and $\hat{p}$ over $[n]$ at earth mover's distance $\eta$. For
$\eta \ge 4$, this is at most $H(p) + \log\eta + 2\log\log\eta + 4$.
\end{restatable}

\begin{remark}
We note that the bound in Theorem~\ref{thm:main} can be sharpened even further
by choosing a noise distribution with a slightly heavier tail. For example,
taking $\hat{\varepsilon}(d) \approx 1/\bigl(d \log d \,(\log\log d)^2\bigr)$
improves the bound to
$
  H(p) + \log \eta + \log\log \eta + 2\log\log\log \eta + O(1)
$
for all sufficiently large $\eta$, and one can continue in the same way with
further iterated logarithms, each time moving the factor $2$ onto a smaller
term. This process never terminates, however: $\sum_d 1/(d \log d)$ diverges,
so this approach cannot give
$H(p) + \log\eta + \log\log\eta + O(1)$. Since these refinements only affect
lower-order terms and make the analysis less transparent, we do not pursue
them.
\end{remark}

\subsubsection{A Matching Lower Bound}
We also complement Theorem~\ref{thm:main} with a lower bound showing that both
leading constants are optimal. The bound holds for both deterministic and randomized
algorithms.

\begin{restatable}{theorem}{lowerbound}\label{thm:lower}
For every algorithm, there are distributions $p$ and $\hat{p}$ over $[n]$ at earth
mover's distance $\eta$, with $H(p)$ and $\eta$ arbitrarily large, independently of
each other, on which it uses at least $H(p) + \log \eta$ queries in expectation.
\end{restatable}

Intuitively, the two terms are the costs of two separate tasks. We divide the array
into $N$ blocks of equal length. The prediction is uniform over the first indices of
the blocks, while the true distribution is uniform over one \emph{unknown} index in
every block. To find the target, the algorithm has to determine both its block and its
position inside the block. There are $N$ equally likely blocks, which accounts for
$\log N = H(p)$ queries. The prediction says nothing about the position inside the
block, and since the blocks have length about $2\eta$, this accounts for another
$\log \eta$ queries. We refer the reader to Section~\ref{sec:lower} for more detail.

Together, Theorems~\ref{thm:main} and~\ref{thm:lower} determine the optimal
worst-case query complexity up to lower-order terms. Table~\ref{tab:bounds} summarizes
the bounds we obtain.

\begin{table}[t]
\centering
\begin{tabular}{ll}
\toprule
 & Expected number of queries \\
\midrule
Binary search & at most $\lfloor \log n \rfloor + 1$ \\
Dinitz et al.~\cite{3737916.3740787} & at most $4H(p) + 8\max(\log\eta + 2, 1) + 8$ \\
This paper (Theorem~\ref{thm:main}) & at most $H(p) + \log\eta + 2\log\log\eta + 4$ \\
\midrule
Lower bound (Theorem~\ref{thm:lower}) & at least $H(p) + \log\eta$ \\
\bottomrule
\end{tabular}
\caption{Our bounds compared to previous work, for $\eta \ge 4$. The lower bound
holds in the worst case over $p$ and $\hat{p}$.}
\label{tab:bounds}
\end{table}

\section{Related Work}
\paragraph{Algorithms with predictions.} Algorithms with predictions have
garnered significant attention as an important framework within the ``beyond
worst-case analysis'' of algorithms~\cite{10.1145/3232535, 10.1145/3528087}.
Important work has been done on a wide range of problems, such as
caching~\cite{pmlr-v80-lykouris18a, wei:LIPIcs.APPROX/RANDOM.2020.60}, ski
rental~\cite{cui2026ski}, matching and other graph
problems~\cite{dinitz2021faster, pmlr-v162-chen22v,
doi:10.1137/1.9781611977912.126}, sorting~\cite{NEURIPS2023_544696ef}, and
data structures~\cite{fu2025learningaugmented}.

\paragraph{Binary search with predictions and beyond.} Searching a sorted array
is one of the textbook settings for algorithms with
predictions~\cite{10.1145/3528087}: given a single predicted location, the
folklore doubling binary search, which goes back to the unbounded search of
Bentley and Yao~\cite{BENTLEY197682}, finds the hidden index with $O(\log \eta)$
queries, where $\eta$ is the distance between the predicted and the true
location. Especially related to our work is that of Dinitz et
al.~\cite{3737916.3740787}, who initiate the study of binary search with
\emph{distributional} predictions: instead of a single predicted location, the
algorithm is given a distribution over the possible locations of the hidden
index. Their algorithm is tight up to constant factors, and we give a
significant sharpening of their result: we determine the optimal query
complexity up to lower-order terms, including the leading constant. Megow,
Stein, and Verschae~\cite{megow2026distributionallyrobustsearchpower} study a distributionally
robust variant, in which the algorithm is given only partial information about
the target distribution, such as its CDF up to a known error, a set of
quantiles, or moments, and is compared multiplicatively against the optimal
strategy for the true distribution. In contrast, we follow the model
of~\cite{3737916.3740787}: the error is measured in earth mover's distance, it
is not known to the algorithm, and our guarantee is additive in the entropy.
Beyond sorted arrays, a recent line of work generalizes the problem from paths
to trees, first with point
predictions~\cite{dong2026treesearchpredictions} and then with distributional
predictions~\cite{dinitz2026treesearchdistributionalpredictions}.

\section{Preliminaries and Notation}
Throughout the paper, $\log$ denotes $\log_2$ and $[n] = \{1, \dots, n\}$.

\paragraph{Problem formulation.} We use the problem formulation of Dinitz et
al.~\cite{3737916.3740787}. Let $a_1 < a_2 < \cdots < a_n$ be a sorted array, and
let the target be drawn from an unknown distribution $p$ over
$\{a_1, \dots, a_n\}$. Since only the order of the elements matters, we identify
each $a_i$ with its index $i$ and view $p$ as a distribution over $[n]$. We are
also given a predicted distribution $\hat{p}$ over $[n]$, whose quality is
unknown. A query $k \in [n]$ reveals whether the target $j$ satisfies $j < k$,
$j = k$, or $j > k$. Our goal is to find a search strategy that makes the
expected number of queries
\[
  \mathop{\mathbb{E}}_{j \sim p}\bigl[\mathrm{cost}(j)\bigr]
  \;=\; \sum_{j \in [n]} p_j \,\mathrm{cost}(j)
\]
as small as possible, where $\mathrm{cost}(j)$ (in expectation, if the strategy is randomized) is the number of queries the
strategy makes until it queries the target $j$.

\paragraph{Notation.} To quantify the difficulty of an instance, we use
$H(p) = \sum_{j \in [n]} p_j \log (1/p_j)$ to denote the Shannon entropy of the
true distribution $p$, with the convention $0 \log (1/0) = 0$, and $\eta$ to
denote the earth mover's distance between $p$ and $\hat{p}$, which is the minimum
cost of transforming $\hat{p}$ into $p$ when moving one unit of probability mass
from index $i$ to index $j$ costs $|i-j|$. Formally,
\[
  \eta \;=\; \min_{\pi} \; \sum_{i,j \in [n]} \pi(i,j)\, |i-j| ,
\]
where the minimum is over all couplings $\pi$ of $\hat{p}$ and $p$, that is, all
$\pi : [n] \times [n] \to \mathbb{R}_{\ge 0}$ with
$\sum_{j} \pi(i,j) = \hat{p}_i$ for every $i$ and $\sum_{i} \pi(i,j) = p_j$ for
every $j$.

\paragraph{The weighted median algorithm.}When we say the \emph{weighted median algorithm} with weights
$w$~\cite{10.1007/BF00264289}, we mean repeatedly querying
the weighted median, with respect to $w$, of the indices that can still be the
target, until the target is found.

\paragraph{Convolution.} Finally, for a distribution $\varepsilon$ over $\mathbb{Z}$, the convolution of
$\hat{p}$ with $\varepsilon$ is
\[
  (\hat{p} \ast \varepsilon)(j) \;=\; \sum_{i \in [n]} \hat{p}_i \,\varepsilon(j-i) ,
\]
which is the distribution of $I + Z$ for independent $I \sim \hat{p}$ and
$Z \sim \varepsilon$.

\section{The Algorithm}\label{sec:algorithm}
We are now ready to introduce our main algorithm. We first define the
``one-size-fits-all'' noise distribution $\hat{\varepsilon}$ from
Section~\ref{The (Re)weighted Median Algorithm}, with which we convolve the predicted distribution
$\hat{p}$. For $z \in \mathbb{Z}$, let
\[
  \hat{\varepsilon}(z) \;=\; \frac{c}{(|z|+2)\,\log^2(|z|+2)} ,
\]
where $c$ is the normalizing constant for which
$\sum_{z \in \mathbb{Z}} \hat{\varepsilon}(z) = 1$. This is well defined because
$\sum_{k \ge 2} 1/(k \log^2 k)$ converges. The shift by $2$ only ensures that the
logarithm is at least $1$.

Our main algorithm (Algorithm~\ref{alg:main}) convolves $\hat{p}$ with
$\hat{\varepsilon}$ once, and then runs the weighted median algorithm on the resulting
weights.

\begin{algorithm}
\caption{The (Re)weighted Median Algorithm}\label{alg:main}
\begin{algorithmic}[1]
\State compute $w(j) = (\hat{p} \ast \hat{\varepsilon})(j)$ for every $j \in [n]$
\State run weighted median with respect to $w$
\end{algorithmic}
\end{algorithm}

\section{Analysis of the Main Algorithm}\label{sec:proof of upper bound}
In this section we analyze Algorithm~\ref{alg:main} and prove our main upper bound (Theorem~\ref{thm:main}).

First we look at the noise distribution $\hat{\varepsilon}$ of Section~\ref{sec:algorithm}. The weighted median
algorithm finds an index of weight $w$ within about $\log(1/w)$ queries, and an
index at distance $d$ from a predicted index receives an $\hat{\varepsilon}(d)$
fraction of its mass through the convolution. We can therefore think of
$\log(1/\hat{\varepsilon}(d))$ as the price, in queries, of a single prediction
error of magnitude $d$. Since $\hat{\varepsilon}(d)$ is proportional to
$1/(d \log^2 d)$ up to lower-order terms, this price is
$\log d + O(\log\log d)$. The following lemma makes this precise.

\begin{lemma}\label{lem:noise}
For $x \ge 0$, let
\[
  g(x) \;=\; \log(x+2) + 2\log\log(x+2) + \log(1/c) .
\]
Then $\log(1/\hat{\varepsilon}(d)) = g(d)$ for every integer $d \ge 0$.
Moreover, $g$ is concave, and $\log(1/c) \le 1$.
\end{lemma}

\begin{proof}
The first part follows from the definition. For concavity, note that $x \mapsto \log(x+2)$ is concave and at least $1$ for $x \ge 0$, and that $u \mapsto \log u$ is concave and increasing for $u \ge 1$. Their composition $\log\log(x+2)$ is therefore concave, and so is $g$.

It remains to bound $c$. Since $\hat{\varepsilon}$ sums to $1$, dividing by $c$ gives
\begin{align*}
  \frac1c
  \;&=\; \sum_{z \in \mathbb{Z}} \frac{1}{(|z|+2)\log^2(|z|+2)} \\
  \;&=\; \frac{1}{2\log^2 2} + 2\sum_{z \ge 1} \frac{1}{(z+2)\log^2(z+2)}
  \;=\; \frac12 + 2\sum_{k \ge 3} \frac{1}{k\log^2 k} ,
\end{align*}
The terms of the last sum are decreasing in $k$, so
\[
  \sum_{k \ge 3} \frac{1}{k\log^2 k}
  \;\le\; \frac{1}{3\log^2 3} + \int_3^\infty \frac{dx}{x\log^2 x}
  \;=\; \frac{1}{3\log^2 3} + \frac{(\ln 2)^2}{\ln 3}
  \;<\; 0.58 .
\]
Hence $1/c < 2$, that is, $\log(1/c) < 1$.
\end{proof}

Next we recall the following fact about the weighted median algorithm.

\begin{remark}\label{rem:median}
Let $w(j) > 0$ for every $j \in [n]$, and suppose that
$\sum_{j \in [n]} w(j) \le 1$. Then the weighted median algorithm with weights
$w$ finds every target $j$ using
$\mathrm{cost}(j) \le \log(1/w(j)) + 1$ queries. Indeed, every query that misses
the target at least halves the total weight of the remaining indices, so after
$t$ misses this weight is at most $2^{-t}$. Since the target itself always
remains, $w(j) \le 2^{-t}$, that is, $t \le \log(1/w(j))$. The query that hits
$j$ adds one.
\end{remark}

By Remark~\ref{rem:median}, it remains to bound the average of $\log(1/w(j))$
over the target. This is where the prediction error enters.

\begin{lemma}\label{lem:weights}
The weights $w = \hat{p} \ast \hat{\varepsilon}$ are positive, sum to at most $1$
over $[n]$, and satisfy
\[
  \sum_{j \,:\, p_j > 0} p_j \log\frac{1}{w(j)} \;\le\; H(p) + g(\eta) .
\]
\end{lemma}

\begin{proof}
The weights are positive because $\hat{\varepsilon}$ is positive everywhere, and
\begin{align*}
  \sum_{j \in [n]} w(j)
  \;&=\; \sum_{j \in [n]} \sum_{i \in [n]} \hat{p}_i \,\hat{\varepsilon}(j-i)
  \;=\; \sum_{i \in [n]} \hat{p}_i \sum_{j \in [n]} \hat{\varepsilon}(j-i) \\
  \;&\le\; \sum_{i \in [n]} \hat{p}_i \sum_{z \in \mathbb{Z}} \hat{\varepsilon}(z)
  \;=\; \sum_{i \in [n]} \hat{p}_i
  \;=\; 1.
\end{align*}

Let $\pi$ be an optimal coupling of $\hat{p}$ and $p$, and fix $j$ with
$p_j > 0$. Since $\pi(i,j) \le \hat{p}_i$ for every $i$, and $\hat{\varepsilon}$
is symmetric,
\[
  w(j) \;=\; \sum_{i \in [n]} \hat{p}_i \,\hat{\varepsilon}(j-i)
  \;\ge\; \sum_{i \in [n]} \pi(i,j) \,\hat{\varepsilon}(|i-j|)
  \;=\; p_j \sum_{i \in [n]} \frac{\pi(i,j)}{p_j} \,\hat{\varepsilon}(|i-j|) .
\]
The coefficients $\pi(i,j)/p_j$ sum to $1$ over $i$. Taking logarithms and applying Jensen's inequality, with the coefficients $\pi(i,j)/p_j$, we obtain
\begin{align*}
  \log\frac{1}{w(j)}
  \;&\le\; \log\frac{1}{p_j}
     - \log\Biggl( \sum_{i \in [n]} \frac{\pi(i,j)}{p_j}\,
       \hat{\varepsilon}(|i-j|) \Biggr) \\
  \;&\le\; \log\frac{1}{p_j}
     + \sum_{i \in [n]} \frac{\pi(i,j)}{p_j}
       \log\frac{1}{\hat{\varepsilon}(|i-j|)} \\
  \;&=\; \log\frac{1}{p_j}
     + \sum_{i \in [n]} \frac{\pi(i,j)}{p_j}\, g(|i-j|) ,
\end{align*}
where the last step is Lemma~\ref{lem:noise}.
Since $g$ is concave, multiplying by $p_j$ and summing over $j$, we obtain
$
  \sum_{j \,:\, p_j > 0} p_j \log\frac{1}{w(j)}
  \le\; H(p) + \sum_{i,j \in [n]} \pi(i,j)\, g(|i-j|) 
 \le\; H(p) + g\Biggl( \sum_{i,j \in [n]} \pi(i,j)\, |i-j| \Biggr)
  \;=\; H(p) + g(\eta).
$
\end{proof}

We are now ready to show that Algorithm~\ref{alg:main} satisfies our main upper
bound, which we restate below for convenience.

\mainresult*

\begin{proof}
By Lemma~\ref{lem:weights} and
Remark~\ref{rem:median}, we have
\[
  \mathop{\mathbb{E}}_{j \sim p}\bigl[\mathrm{cost}(j)\bigr]
  \;\le\; \sum_{j \,:\, p_j > 0} p_j \log\frac{1}{w(j)} + 1
  \;\le\; H(p) + g(\eta) + 1.
\]
By the definition of $g$
and $\log(1/c) \le 1$ (Lemma~\ref{lem:noise}), this is at most
\[
  H(p) + \log(\eta+2) + 2\log\log(\eta+2) + 2 .
\]
For $\eta \ge 4$, we have $\log(\eta+2) \le \log\eta + 1$ and
$\log\log(\eta+2) \le \log\log\eta + \frac12$, so the expected number of queries
is at most
$
  H(p) + \log\eta + 2\log\log\eta + 4 .
$
\end{proof}

\section{Proof of the Lower Bound}\label{sec:lower}
In this section we prove our main lower bound, Theorem~\ref{thm:lower}, which we restate below for
convenience.

\lowerbound*

\begin{proof}
Let $N \ge 2$ be an even integer, let $w \ge 1$ be an integer, and let
$n = N(w+1)$. We divide $[n]$ into $N$ blocks of $w+1$ consecutive indices, and
denote the first indices of the blocks by $s_1, \dots, s_N$. The prediction
$\hat{p}$ is the uniform distribution on $\{s_1, \dots, s_N\}$. It is the same in all
of our instances.

\paragraph{Hard instances.}
The true distribution places its mass on one unknown index in every block. Formally,
let $\delta \in \{0, \dots, w\}^N$ be a vector of shifts with
$\delta_{2i} = w - \delta_{2i-1}$ for every $1 \le i \le N/2$, and let $p^{\delta}$
be the uniform distribution on $\{s_1 + \delta_1, \dots, s_N + \delta_N\}$. These
$N$ indices lie in different blocks, so they are distinct and
$H(p^{\delta}) = \log N$.

We pair up the blocks so that the earth mover's distance $\eta$ between
$p^{\delta}$ and $\hat{p}$ is the same for every $\delta$, namely
\[
  \eta \;=\; \frac1N \sum_{r=1}^{N} \delta_r \;=\; \frac{w}{2} .
\]
Indeed, moving the mass of every $s_r$ to $s_r + \delta_r$ has exactly this cost. No
coupling $\pi$ of $\hat{p}$ and $p^{\delta}$ is cheaper, since
\begin{align*}
  \sum_{i,j \in [n]} \pi(i,j)\,|i-j|
  \;&\ge\; \sum_{i,j \in [n]} \pi(i,j)\,(j-i)
  \;=\; \sum_{j \in [n]} p^{\delta}_j \, j - \sum_{i \in [n]} \hat{p}_i \, i \\
  \;&=\; \frac1N \sum_{r=1}^{N} (s_r + \delta_r) - \frac1N \sum_{r=1}^{N} s_r
  \;=\; \frac1N \sum_{r=1}^{N} \delta_r .
\end{align*}
Figure~\ref{fig:lower-bound} shows these instances for $N = 2$ and $w = 3$.
\input{lower_bound_figure}

\paragraph{Reduction to a uniform target.}
For every $j \in [n]$, let $\mathrm{cost}(j)$ be the expected number of queries that
the algorithm makes on input $\hat{p}$ when the target is $j$. The algorithm may be
adaptive, but its queries depend only on $\hat{p}$, its internal randomness, and the
previous answers, and the answers depend only on $j$. So $\mathrm{cost}(j)$ does not
involve $\delta$, and the expected number of queries on the instance
$(p^{\delta}, \hat{p})$ is $\sum_{j \in [n]} p^{\delta}_j \,\mathrm{cost}(j)$.

Now choose $\delta$ uniformly at random among all vectors as above. Then every
$\delta_r$ is uniform on $\{0, \dots, w\}$: for odd $r$ by construction, and for even
$r$ because $\delta_r = w - \delta_{r-1}$. Consider any index $j \in [n]$, and write
$j = s_r + a$ with $0 \le a \le w$, where $r$ is the block of $j$. We have
$p^{\delta}_j = 1/N$ if $\delta_r = a$, and $p^{\delta}_j = 0$ otherwise. Therefore,
\[
  \mathop{\mathbb{E}}_{\delta}\bigl[p^{\delta}_j\bigr]
  \;=\; \frac{1}{w+1} \cdot \frac1N \;=\; \frac1n ,
\]
that is, the target is uniform on $[n]$ when $\delta$ is random. By linearity of
expectation,
\[
  \mathop{\mathbb{E}}_{\delta} \Biggl[ \sum_{j \in [n]} p^{\delta}_j
  \,\mathrm{cost}(j) \Biggr]
  \;=\; \frac1n \sum_{j \in [n]} \mathrm{cost}(j) .
\]
Hence there is a vector $\delta$ with
\begin{equation}\label{eq:hard-delta}
  \sum_{j \in [n]} p^{\delta}_j \,\mathrm{cost}(j)
  \;\ge\; \frac1n \sum_{j \in [n]} \mathrm{cost}(j) .
\end{equation}
We fix this $\delta$. The instance $(p^{\delta}, \hat{p})$ is the hard instance for
this algorithm.

\paragraph{Counting.}
It remains to bound the right-hand side of~\eqref{eq:hard-delta}. We first reduce to deterministic algorithms. If the algorithm is randomized, let
$\mathrm{cost}_{\omega}(j)$ be the number of queries it makes on target $j$ when its
internal randomness is $\omega$, so that
$\mathrm{cost}(j) = \mathbb{E}_{\omega}[\mathrm{cost}_{\omega}(j)]$. For every fixed
$\omega$ the algorithm is deterministic, so if the bound below holds for all
deterministic algorithms, then averaging it over $\omega$ gives the same bound for
$\mathrm{cost}(j)$. We may therefore assume that the algorithm is deterministic. If $\mathrm{cost}(j) = t$, then the first $t-1$ answers are all
``smaller'' or ``larger'', and they determine the $t$-th query, which is $j$. So at
most $2^{t-1}$ indices have cost exactly $t$, and fewer than $2^t$ indices have cost
at most $t$. With $T = \lceil \log n \rceil$, this gives
\[
  \frac1n \sum_{j \in [n]} \mathrm{cost}(j)
  \;=\; \frac1n \sum_{t \ge 0} \bigl|\{ j \in [n] : \mathrm{cost}(j) > t \}\bigr|
  \;\ge\; \frac1n \sum_{t=0}^{T-1} (n - 2^t)
  \;\ge\; T - \frac{2^T}{n} .
\]
Write $T = \log n + \theta$ with $0 \le \theta < 1$. Then
$2^T/n = 2^{\theta} \le 1 + \theta$, so the right-hand side is at least
$\log n - 1$.

\paragraph{Conclusion.}
By~\eqref{eq:hard-delta}, the expected number of queries on the instance
$(p^{\delta}, \hat{p})$ is at least
\[
  \log n - 1 \;=\; \log N + \log\frac{w+1}{2}
  \;\ge\; \log N + \log\frac{w}{2}
  \;=\; H(p^{\delta}) + \log \eta .
\]
Since $H(p^{\delta}) = \log N$ and $\eta = w/2$, both can be made arbitrarily large,
independently of each other, by the choice of $N$ and $w$.
\end{proof}

\clearpage
\section*{AI Usage Statement}
The algorithm, the lower bound, and their proofs were developed by Claude (Anthropic;
models Opus 5.6 and Fable 5.2) in response to prompts from the author. Claude also help
drafted parts of the text and produced the figures. The author posed the problem,
revised the paper, verified all proofs, and takes full responsibility for its content.

\bibliographystyle{alphaurl}
\bibliography{references}

\end{document}

%% file: idea_figure.tex
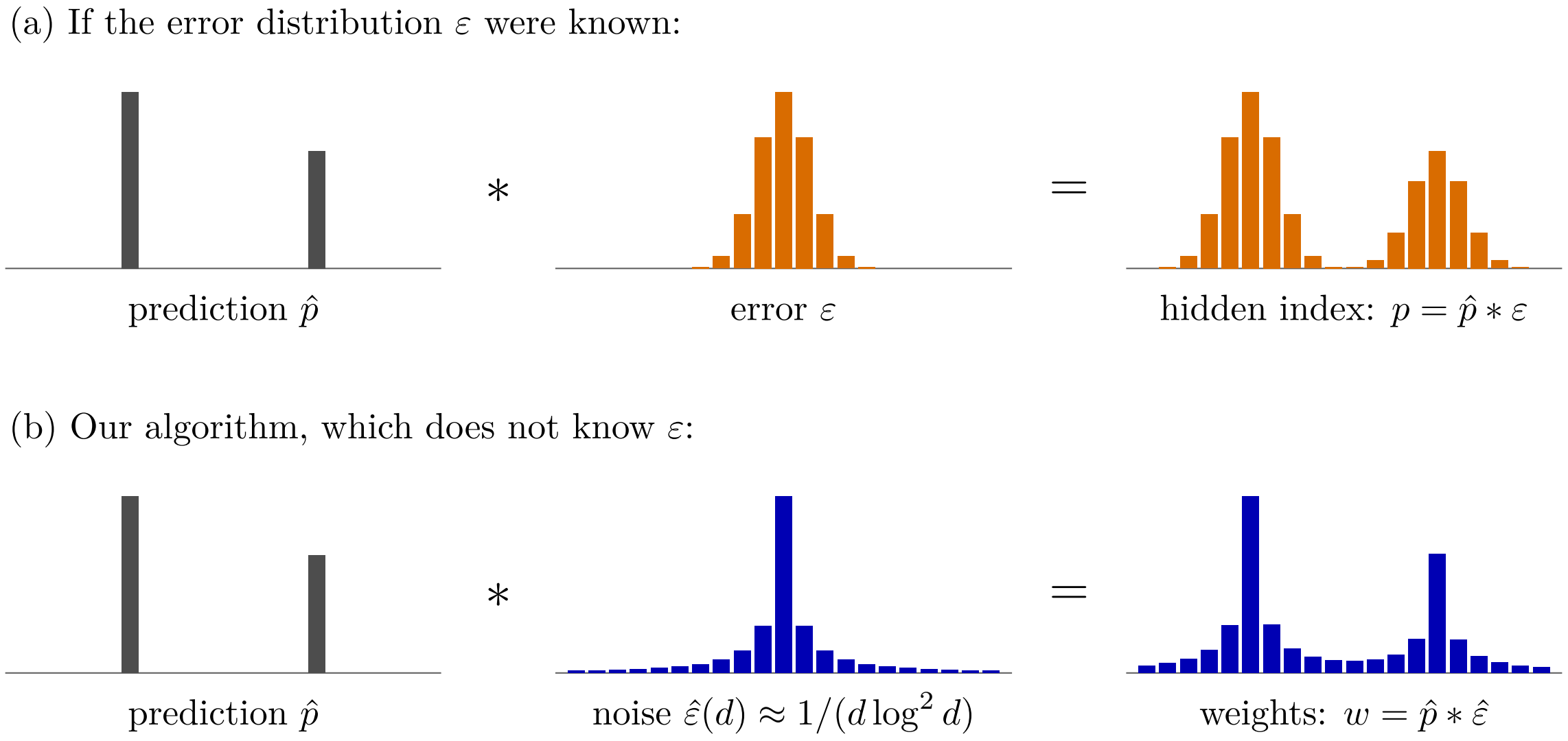
\begin{figure}[t]
\centering
\begin{tikzpicture}[font=\small]
  \node[right] at (-0.1, 2.35) {(a) If the error distribution $\varepsilon$ were known:};
  \node[right] at (-0.1, -1.55) {(b) Our algorithm, which does not know $\varepsilon$:};
  \begin{scope}[xshift=0cm, yshift=0cm]
    \draw[black!60] (0, 0) -- (4.2, 0);
    \foreach \j/\h in {
        6/1.700, 15/1.133}
      \fill[black!70] (0.2*\j-0.08, 0) rectangle (0.2*\j+0.08, \h);
    \node[below, text height=1.7ex, text depth=0.5ex] at (2.1, -0.08) {prediction $\hat{p}$};
  \end{scope}
  \node at (4.75, 0.75) {\Large $\ast$};
  \begin{scope}[xshift=5.3cm, yshift=0cm]
    \draw[black!60] (0, 0) -- (4.4, 0);
    \foreach \j/\h in {
        7/0.015, 8/0.119, 9/0.521, 10/1.265, 11/1.700, 12/1.265, 13/0.521,
        14/0.119, 15/0.015}
      \fill[orange!85!black] (0.2*\j-0.08, 0) rectangle (0.2*\j+0.08, \h);
    \node[below, text height=1.7ex, text depth=0.5ex] at (2.2, -0.08) {error $\varepsilon$};
  \end{scope}
  \node at (10.25, 0.75) {\Large $=$};
  \begin{scope}[xshift=10.8cm, yshift=0cm]
    \draw[black!60] (0, 0) -- (4.2, 0);
    \foreach \j/\h in {
        2/0.015, 3/0.119, 4/0.521, 5/1.265, 6/1.700, 7/1.265, 8/0.521,
        9/0.119, 10/0.016, 11/0.011, 12/0.079, 13/0.347, 14/0.843, 15/1.133,
        16/0.843, 17/0.347, 18/0.079, 19/0.010}
      \fill[orange!85!black] (0.2*\j-0.08, 0) rectangle (0.2*\j+0.08, \h);
    \node[below, text height=1.7ex, text depth=0.5ex] at (2.1, -0.08) {hidden index: $p = \hat{p} \ast \varepsilon$};
  \end{scope}
  \begin{scope}[xshift=0cm, yshift=-3.9cm]
    \draw[black!60] (0, 0) -- (4.2, 0);
    \foreach \j/\h in {
        6/1.700, 15/1.133}
      \fill[black!70] (0.2*\j-0.08, 0) rectangle (0.2*\j+0.08, \h);
    \node[below, text height=1.7ex, text depth=0.5ex] at (2.1, -0.08) {prediction $\hat{p}$};
  \end{scope}
  \node at (4.75, -3.15) {\Large $\ast$};
  \begin{scope}[xshift=5.3cm, yshift=-3.9cm]
    \draw[black!60] (0, 0) -- (4.4, 0);
    \foreach \j/\h in {
        1/0.022, 2/0.026, 3/0.031, 4/0.038, 5/0.047, 6/0.062, 7/0.085,
        8/0.126, 9/0.212, 10/0.451, 11/1.700, 12/0.451, 13/0.212, 14/0.126,
        15/0.085, 16/0.062, 17/0.047, 18/0.038, 19/0.031, 20/0.026, 21/0.022}
      \fill[blue!70!black] (0.2*\j-0.08, 0) rectangle (0.2*\j+0.08, \h);
    \node[below, text height=1.7ex, text depth=0.5ex] at (2.2, -0.08) {noise $\hat{\varepsilon}(d) \approx 1/(d \log^2 d)$};
  \end{scope}
  \node at (10.25, -3.15) {\Large $=$};
  \begin{scope}[xshift=10.8cm, yshift=-3.9cm]
    \draw[black!60] (0, 0) -- (4.2, 0);
    \foreach \j/\h in {
        1/0.070, 2/0.094, 3/0.136, 4/0.223, 5/0.461, 6/1.700, 7/0.467,
        8/0.235, 9/0.156, 10/0.125, 11/0.117, 12/0.130, 13/0.177, 14/0.328,
        15/1.148, 16/0.320, 17/0.159, 18/0.100, 19/0.071, 20/0.054}
      \fill[blue!70!black] (0.2*\j-0.08, 0) rectangle (0.2*\j+0.08, \h);
    \node[below, text height=1.7ex, text depth=0.5ex] at (2.1, -0.08) {weights: $w = \hat{p} \ast \hat{\varepsilon}$};
  \end{scope}
\end{tikzpicture}
\caption{The idea behind our algorithm. (a)~If the hidden index is the predicted
index plus an independent error drawn from a known distribution $\varepsilon$, then
it is distributed exactly as $\hat{p} \ast \varepsilon$, and we can run the
weighted median algorithm on this distribution. (b)~Since we do not know the error,
we convolve $\hat{p}$ with a single heavy-tailed distribution $\hat{\varepsilon}$
instead, which gives every index a positive weight.}
\label{fig:idea}
\end{figure}

%% file: lower_bound_figure.tex
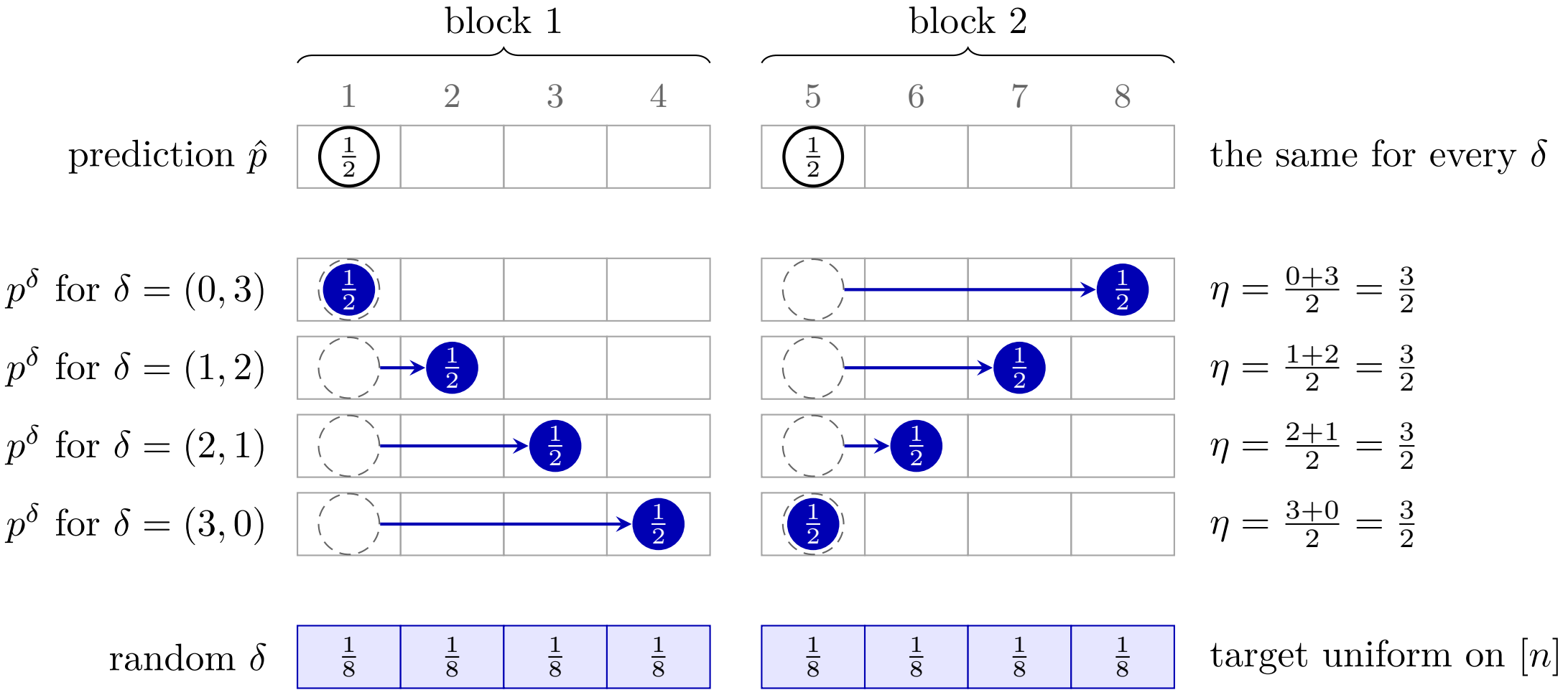
\begin{figure}[t]
\centering
\begin{tikzpicture}[x=0.95cm, y=0.72cm, >=stealth, font=\small,
    cell/.style={draw=black!35},
    start/.style={circle, draw=black!60, densely dashed, minimum size=5.6mm, inner sep=0pt},
    pred/.style={circle, draw, thick, minimum size=5.4mm, inner sep=0pt, font=\scriptsize},
    hit/.style={circle, fill=blue!70!black, text=white, minimum size=4.8mm, inner sep=0pt, font=\scriptsize}]
  \foreach \x/\j in {1/1, 2/2, 3/3, 4/4, 5.5/5, 6.5/6, 7.5/7, 8.5/8}
    \node[black!60, font=\footnotesize] at (\x, 0.78) {$\j$};
  \draw[decorate, decoration={brace, amplitude=4pt}] (0.5, 1.2) -- (4.5, 1.2)
    node[midway, above=4pt] {block $1$};
  \draw[decorate, decoration={brace, amplitude=4pt}] (5, 1.2) -- (9, 1.2)
    node[midway, above=4pt] {block $2$};
  \foreach \y in {0, -1.7, -2.7, -3.7, -4.7}
    \foreach \x in {1, 2, 3, 4, 5.5, 6.5, 7.5, 8.5}
      \draw[cell] (\x-0.5, \y-0.4) rectangle (\x+0.5, \y+0.4);
  \node[left] at (0.35, 0) {prediction $\hat{p}$};
  \foreach \x in {1, 5.5} \node[pred] at (\x, 0) {$\frac12$};
  \node[right] at (9.2, 0) {the same for every $\delta$};
  \foreach \y/\a/\b in {-1.7/0/3, -2.7/1/2, -3.7/2/1, -4.7/3/0} {
    \node[left] at (0.35, \y) {$p^{\delta}$ for $\delta = (\a, \b)$};
    \node[start] (s) at (1, \y) {};
    \node[start] (t) at (5.5, \y) {};
    \node[hit] (u) at (1+\a, \y) {$\frac12$};
    \node[hit] (v) at (5.5+\b, \y) {$\frac12$};
    \ifnum\a>0 \draw[->, thick, blue!70!black] (s) -- (u); \fi
    \ifnum\b>0 \draw[->, thick, blue!70!black] (t) -- (v); \fi
    \node[right] at (9.2, \y) {$\eta = \frac{\a + \b}{2} = \frac32$};
  }
  \foreach \x in {1, 2, 3, 4, 5.5, 6.5, 7.5, 8.5} {
    \draw[blue!70!black, fill=blue!10] (\x-0.5, -6.8) rectangle (\x+0.5, -6);
    \node[font=\scriptsize] at (\x, -6.4) {$\frac18$};
  }
  \node[left] at (0.35, -6.4) {random $\delta$};
  \node[right] at (9.2, -6.4) {target uniform on $[n]$};
\end{tikzpicture}
\caption{The hard instances in the proof of Theorem~\ref{thm:lower} for $N = 2$
and $w = 3$, so $n = 8$. The prediction $\hat{p}$ is uniform on the first index of
each block (dashed circles), and the true distribution $p^{\delta}$ is uniform on
the solid indices. The two shifts always sum to $w$, so $\eta = w/2$ for every
$\delta$. Every index is hit by exactly one $\delta$, so for a random $\delta$ the
target is uniform on $[n]$.}
\label{fig:lower-bound}
\end{figure}